\documentclass[aps,prb,twocolumn,superscriptaddress]{revtex4-2}
\usepackage{graphicx}
\usepackage{dcolumn}
\usepackage{bm}
\usepackage{times}
\usepackage{amsmath}
\usepackage{amssymb}
\usepackage{xcolor}
\usepackage[hypertexnames=false]{hyperref}
\definecolor{linkblue}{RGB}{20,80,150}
\definecolor{citegreen}{RGB}{25,115,80}
\definecolor{urlblue}{RGB}{30,95,165}

\hypersetup{
  colorlinks=true,
  linkcolor=linkblue,
  citecolor=citegreen,
  urlcolor=urlblue
}

\makeatletter
\def\moverlay{\mathpalette\mov@rlay}
\def\mov@rlay#1#2{\leavevmode\vtop{%
   \baselineskip\z@skip \lineskiplimit-\maxdimen
   \ialign{\hfil$\m@th#1##$\hfil\cr#2\crcr}}}
\newcommand{\charfusion}[3][\mathord]{
    #1{\ifx#1\mathop\vphantom{#2}\fi
        \mathpalette\mov@rlay{#2\cr#3}
      }
    \ifx#1\mathop\expandafter\displaylimits\fi}
\makeatother
\newcommand{\dirprod}{\charfusion[\mathop]{\prod}{\otimes}}
\newtheorem{theorem}{Theorem}
\newtheorem{lemma}{Lemma}
\newtheorem{corollary}{Corollary}

\begin{document}

\title{Long-range column order and spectral quasi-degeneracy in the quantum compass model}
\author{Kirill Shtengel}
\affiliation{Department of Physics and Astronomy, University of California,
Riverside, CA 92521, USA}

\date{\today}

\begin{abstract}
We prove that for $J_z>2J_x$ every column of the two-dimensional quantum compass model carries long-range order of $\sigma^z$ in its ground state, with $\langle\sigma^z_{i,j}\sigma^z_{i,j'}\rangle\geq\left(1-4J_x^2/J_z^2\right)^{1/4}$ in the thermodynamic limit. The proof combines Griffiths--Ginibre correlation inequalities with an exactly solvable comparison model, an Ising chain in a static transverse field of strength $2J_x$. From the column order we deduce, by a tower-of-states argument, that the lowest energy in any symmetry sector differing from the homogeneous ground sector in $k$ of its $L_x$ column parities exceeds the ground-state energy by at most $C J_x k/L_z$. Hence for $L_x\ll L_z$ the lowest states of all $2^{L_x}$ symmetry sectors become asymptotically degenerate with the ground state, while on $L\times L$ lattices this holds for all sectors differing from the ground sector in $o(L)$ column parities. In particular, the ground state cannot be both finitely degenerate and gapped: either its exact degeneracy grows with the system size or the gap above it closes in the thermodynamic limit. We discuss what is missing for the full $2^{L}$-fold degeneracy on lattices of aspect ratio of order one.
\end{abstract}

\maketitle

\section{Introduction}
\label{sec:model}

The two-dimensional quantum compass model on the square lattice is given by the Hamiltonian
\begin{equation}\label{eq:QC_hamiltonian}
  \mathcal{H}
  =-\sum_{i,j}\left(J_x\sigma_{i,j}^x\sigma_{i+1,j}^x
    + J_z\sigma_{i,j}^z\sigma_{i,j+1}^z\right),
\end{equation}
where $(i,j)$ labels the sites of an $L_x\times L_z$ lattice, $i=1,\ldots,L_x$ along the $x$-direction and $j=1,\ldots,L_z$ along the $z$-direction, and $\sigma^{x,z}$ are Pauli matrices. The $\sigma^x\sigma^x$ interaction acts on the horizontal bonds and the $\sigma^z\sigma^z$ interaction on the vertical ones. Throughout we take $J_x,J_z>0$; the signs of the couplings are immaterial on a lattice with open boundaries (or with periodic boundaries and even $L_x$, $L_z$): rotating a single spin by $\pi$ about the $y$-axis changes the sign of the couplings on the four adjacent bonds, so rotating the spins of every other row flips the sign of all $J_z$ couplings, and rotating the spins of every other column flips the sign of all $J_x$ couplings. The model is also invariant under the exchange $J_x\leftrightarrow J_z$: a rotation of all spins by $\pi/2$ about the $y$-axis followed by a rotation of the lattice by the same angle (which exchanges $L_x$ and $L_z$) maps Eq.~(\ref{eq:QC_hamiltonian}) onto itself with the couplings interchanged. This unitary equivalence is usually referred to as the self-duality of the model~\cite{Nussinov2005}; it allows us to restrict our attention to $0<J_x\leq J_z$. The model is further dual to the plaquette model of Xu and Moore and to arrays of $p+ip$ superconductors~\cite{Xu2004,Xu2005a,Nussinov2005}.

The degeneracy of the spectrum of this model has been a source of some confusion. What can be established rigorously is a two-fold degeneracy of every level, for any couplings and any system size~\cite{Doucot2005a}. To see this, introduce the two families of operators
\begin{equation}\label{eq:Px}
  \mathcal{P}_i
  = \prod_{j}\sigma_{i,j}^x ,
  \qquad
  \mathcal{Q}_j
  = \prod_{i}\sigma_{i,j}^z ,
\end{equation}
the first of which flips all $\sigma^z$ in column $i$ while the second measures the parity of row $j$. Both commute with the Hamiltonian, $\left[\mathcal{P}_i,\mathcal{H}\right]=\left[\mathcal{Q}_j,\mathcal{H}\right]=0$, the $\mathcal{P}_i$ commute among themselves, as do the $\mathcal{Q}_j$, while $\left\{\mathcal{P}_i,\mathcal{Q}_j\right\} = 0$ for every pair, since a column and a row share exactly one site. The last relation forces every eigenspace of $\mathcal{H}$ to be at least two-dimensional. It does not force more: since $\left[\mathcal{P}_i,\mathcal{Q}_j\mathcal{Q}_k\right] = 0$ and $\left[\mathcal{P}_i \mathcal{P}_l,\mathcal{Q}_j\right] = 0$, the group generated by the $\mathcal{P}$'s and $\mathcal{Q}$'s is Abelian up to a single anticommuting pair, and its irreducible representations are exactly two-dimensional~\cite{Doucot2005a}. The claim of Ref.~\onlinecite{Nussinov2005} that every level is at least $\mathcal{O}(2^L)$-fold degenerate is therefore not a consequence of the symmetries, and it is generically false at any finite size: exact diagonalization shows that generic levels, including the ground level, are exactly two-fold degenerate, the remaining $2^L-2$ low-lying states being split by amounts that vanish only as $L\to\infty$~\cite{Dorier2005,Brzezicki2013}. An important feature of the algebraic argument is that it holds for any system size; the resulting two-fold degeneracy cannot be split by finite-size effects.

Contrast this with the perturbative argument for a $2^{L_x}$-fold degeneracy of the ground state in the strongly anisotropic limit $J_x/J_z\ll 1$~\cite{Doucot2005a,Dorier2005}. At $J_x=0$ the model consists of $L_x$ decoupled Ising chains and its ground state is $2^{L_x}$-fold degenerate. The states of this manifold are permuted by the exact symmetries $\mathcal{P}_i$, so diagonal corrections in degenerate perturbation theory cannot split it; the lowest order at which two unperturbed ground states are connected is $L_z$, since one has to flip all spins in two neighbouring chains. The induced splitting should therefore be of order $\left(J_x/J_z\right)^{L_z}$, which vanishes as $L_z\to\infty$. Unlike the algebraic argument, this one yields a degeneracy only in the thermodynamic limit, it is not rigorous (the perturbation series is not controlled uniformly in the system size), and it applies only to the ground states: excited states containing a pair of domain walls in one chain are connected to other states of the same unperturbed energy already in first order.

Numerical studies support the perturbative picture well beyond the perturbative regime. Exact diagonalization of $L\times L$ clusters with $L\leq 5$ and Green's function Monte Carlo on clusters up to $17\times 17$~\cite{Dorier2005} found $2^L$ low-lying states collapsing onto the ground state exponentially fast in $L$ for all $J_x\neq J_z$ accessible to the numerics, with a finite gap to the rest of the spectrum, and $2\times 2^L$ such states at the self-dual point $J_x=J_z$ -- a picture consistent with a level crossing between two $2^L$-fold quasi-degenerate branches on the two sides of the self-dual point. The first-order (level-crossing) nature of the transition at $J_x=J_z$ was confirmed by iPEPS calculations directly in the thermodynamic limit~\cite{Orus2009}, by series expansions~\cite{Oitmaa2011}, was also argued on the basis of a mean-field treatment of the fermionic model obtained by a Jordan--Wigner transformation~\cite{Chen2007}, and is reproduced by a symmetry-respecting mean-field theory built on the two-leg ladder~\cite{Sur2021}. The symmetry structure of the spectrum and the distribution of the low-lying levels over the invariant subspaces were analyzed by exact diagonalization for clusters up to $6\times 6$ in Ref.~\onlinecite{Brzezicki2013}; the model in an in-plane field, where exact ground states exist, was studied in Ref.~\onlinecite{Richards2024}. At finite temperature the only order that survives is a directional (nematic) one -- the anisotropy of the bond energies -- which sets in through a transition of two-dimensional Ising type, as shown by Monte Carlo simulations for the classical~\cite{Mishra2004} and quantum~\cite{Wenzel2008,Wenzel2010} models; the generalized Elitzur theorem~\cite{Batista2005} rules out long-range order of the spins themselves at any $T>0$, since the symmetries $\mathcal{P}_i$ act on one-dimensional subsystems. The chain order underlying the $2^{L}$-fold quasi-degeneracy is thus strictly a zero-temperature phenomenon. A summary of these findings can be found in Ref.~\onlinecite{Nussinov2015}.

While the case for the large ground-state degeneracy in the thermodynamic limit is strong, a rigorous justification of it for the conventional geometries, with boundaries along the lattice axes, has not been given. A purely algebraic route for an \emph{unconventional} lattice termination was taken by Nussinov and Ortiz~\cite{Nussinov2023}: on an open lattice cut from a cylinder at a generic angle, the line symmetries can be grouped into $L$ mutually anticommuting pairs, and the argument of Ref.~\onlinecite{Doucot2005a} then yields at least $2^{L}$-fold degeneracy of every level at any finite size. This count is a property of the termination rather than of the bulk: the line symmetry algebra guarantees a factor of $2^{r}$, with $r$ the rank over $\mathbb{Z}_2$ of the incidence matrix of rows and columns within the open domain, which is $L$ for the staircase edge and merely one for the rectangle; and it applies to every level, including the excited levels that in the rectangular geometry are split at first order in $J_x$, so that the additional multiplets are generated by operators acting at the edge -- much as the degeneracy of the toric code depends on how its boundary is terminated. For the lattice aligned with the axes, the geometry of Refs.~\onlinecite{Dorier2005,Brzezicki2013} and of the present work, the same argument gives the two-fold degeneracy, as noted in Ref.~\onlinecite{Nussinov2023}, and the persistence of the exponential degeneracy when the cut is closed is argued there, rather than proved, under the assumption of exponentially decaying correlations. The present paper takes a different, dynamical route for the conventional geometry: the degeneracy we obtain is asymptotic rather than exact, but it follows from the column order itself, i.e. from the \emph{bulk} properties of the system.

The rigorous results available for this geometry concern the symmetry sectors of the model. Let $\mathcal{V}_{p}$, $p\in\{\pm1\}^{L_x}$, be the joint eigenspaces of the $\mathcal{P}_i$ (the symmetry sectors); the Hilbert space is their direct sum, and each sector contains exactly one of the $2^{L_x}$ unperturbed ground states at $J_x=0$. You, Tian and Lin~\cite{You2010a} proved that (i) for any $J_x,J_z>0$ the ground state of $\mathcal{H}$ restricted to a sector is unique -- a consequence of the Perron--Frobenius theorem, since in a basis where the sector labels are diagonal the off-diagonal elements of $-\mathcal{H}$ are non-negative and connect the whole sector -- and (ii) the two homogeneous sectors, i.e. all $p_i=+1$ or all $p_i=-1$, contain global ground states of $\mathcal{H}$, by a sector-resolved reflection positivity argument.\footnote{Ref.~\onlinecite{You2010a} states these results for the sectors of the row parities $\mathcal{Q}_j$; by the self-duality they hold equally for the sectors of the $\mathcal{P}_i$, which are the relevant ones for $J_x<J_z$, where the $2^{L_x}$ quasi-degenerate states are distinguished by their $\mathcal{P}_i$ eigenvalues and all lie in the two homogeneous $\mathcal{Q}$-sectors. The same methods were applied to the model in a staggered field in Ref.~\onlinecite{He2011}.} By the uniqueness within each sector, the sector ground states are analytic in $J_x/J_z$ and adiabatically connected to the $2^{L_x}$ unperturbed ground states. What is \emph{not} established by these results is whether an inhomogeneous sector can be exactly degenerate with the homogeneous ones or whether the ground-state energies of the $2^{L_x}$ sectors approach each other in the thermodynamic limit.

This paper aims to partially fill this void by proving that, for $J_z>2J_x$, there is a large number of states whose energy approaches that of the ground state in the thermodynamic limit. Specifically, we show that every column carries long-range $\sigma^z$ order in the ground state (Theorem~\ref{thm-1} below), and that the ground-state energy of any sector differing from the homogeneous ground sector in $k$ of its $L_x$ column parities lies within $C J_x k/L_z$ of the global ground-state energy (Theorem~\ref{thm-2}). The first statement is, to our knowledge, the first rigorous lower bound on the spin correlations of this model; the second gives quantitative upper bounds on the sector splittings, which imply asymptotic degeneracy in the regimes described below -- so that the ground state cannot be both finitely degenerate and separated from the rest of the spectrum by a size-independent gap -- and in particular the collapse of all sectors differing from the ground sector in $o(L_z)$ column parities. The full $2^{L_x}$ collapse on lattices with the aspect ratio of order one requires one additional ingredient, which we identify but do not prove.

\section{Main results}
\label{sec:result}

Let us consider the quantum compass model defined by Eq.~(\ref{eq:QC_hamiltonian}) on a 2D square lattice of size $L_x\times L_z$ with open boundary conditions and positive couplings. In what follows we work in the $\sigma^z$ basis. In this basis the $\sigma_{i,j}^z\sigma_{i,j+1}^z$ operators acting on the vertical bonds are diagonal, whereas the $\sigma_{i,j}^x\sigma_{i+1,j}^x$ operators flip two adjacent spins in a horizontal row. Since $J_x>0$, all off-diagonal elements of $-\mathcal{H}$ are non-negative.

\subsection{Strategy}

The physical picture behind the proof is the following. Fix a column $i$ and write $\mathcal{H}=\mathcal{H}'_i+\mathcal{H}_\text{rest}$ with
\begin{equation}\label{eq:even_chain}
  \mathcal{H}^\prime_i = - J_z \sum_{j=1}^{L_z-1} \sigma^z_{i,j} \sigma^z_{i,j+1}
  - J_x \sum_{j=1}^{L_z} \sigma^x_{i,j} \left(\sigma^x_{i-1,j}+ \sigma^x_{i+1,j}\right),
\end{equation}
so that $\mathcal{H}'_i$ contains the chain $i$ together with all bonds attached to it. The operator $\mathcal{H}'_i$ commutes with all $\sigma^x_{i\pm1,j}$. If the neighbouring columns are frozen in a product state $\left|\Xi_{i\pm1}\right\rangle=\dirprod_{j}\left|\sigma^x_{i\pm1,j}\right\rangle$ of $\sigma^x$ eigenstates, $\mathcal{H}'_i$ reduces to an Ising chain in a non-uniform transverse field,
\begin{multline}\label{eq:transverse_field_chain}
  \mathcal{H}^\prime_i \to \mathcal{H}_\text{TFIM}(\Xi_{i-1},\Xi_{i+1})\\
   = - J_z \sum_{j=1}^{L_z-1} \sigma^z_{i,j} \sigma^z_{i,j+1}
  - \sum_{j=1}^{L_z} h_j \,\sigma^x_{i,j},
\end{multline}
with $h_j = J_x \left(\sigma^x_{i-1,j}+ \sigma^x_{i+1,j}\right)\in\{0,\pm 2J_x\}$. For $J_z>2J_x$ every such chain is in its ordered phase. Its two parity sectors, $\mathcal{P}_i=\pm1$, have identical spectra if at least one of the fields vanishes, and spectra that agree level by level up to $2J_z\left(2J_x/J_z\right)^{L_z}$ otherwise (see Appendix~\ref{sec:TFIM}). The signs of the $h_j$ do not matter, as they can be removed by rotating individual spins by $\pi$ about the $z$-axis. In other words: whatever the neighbouring columns do, each spin of column $i$ experiences an effective transverse field of magnitude at most $2J_x$, and a static field of this strength cannot destroy the order along the column.

The field created by the neighbours is of course not static: the $\sigma^z\sigma^z$ terms of columns $i\pm1$ flip pairs of $\sigma^x_{i\pm1,j}$ with amplitude $J_z$, and an argument that conditions on the configuration $\Xi_{i\pm1}$ of the neighbours has to control the matrix elements of these terms between different conditional states. We do not attempt to do this. Instead, we use correlation inequalities of Griffiths--Ginibre type, which hold for the compass model because in the $\sigma^z$ basis all off-diagonal matrix elements of $-\mathcal{H}$ can be chosen non-negative~\cite{Gallavotti1971,Suzuki1973,Pearce1979a,Benassi2016}. They show that the dynamics of the neighbours can only increase the $\sigma^z$ correlations along column $i$ relative to the static worst case, which turns the picture above into a rigorous lower bound on the column order. The quasi-degeneracy of the sector energies is then obtained variationally from the column order, by a tower-of-states argument. The two steps are carried out in Secs.~\ref{sec:LRO} and \ref{sec:collapse}, after the necessary preliminaries.

\subsection{Notation}
Since the commuting operators $\mathcal{P}_i$ can be diagonalised simultaneously, the Hilbert space is the direct sum of the subspaces $\mathcal{V}_p$, $p\in\{\pm1\}^{L_x}$, on which $\mathcal{P}_i=p_i$ for every $i$ (the sector $p$); since every $\mathcal{P}_i$ commutes with $\mathcal{H}$, each $\mathcal{V}_p$ is invariant under $\mathcal{H}$. Let $\mathcal{E}_0(p)$ be the lowest eigenvalue of $\mathcal{H}$ in $\mathcal{V}_p$. Since $\mathcal{Q}_j$ maps $\mathcal{V}_p$ onto $\mathcal{V}_{-p}$ and commutes with $\mathcal{H}$, $\mathcal{E}_0(p)=\mathcal{E}_0(-p)$ exactly.

Let $\mathcal{E}_0$ be the ground-state energy of $\mathcal{H}$, i.e. $\mathcal{E}_0 = \min_p \mathcal{E}_0(p)$, and $\mathcal{G}=\ker(\mathcal{H}-\mathcal{E}_0)$ its ground state manifold. Note that $\mathcal{G}$ consists of the \emph{exact} ground states, i.e. the states with energy $\mathcal{E}_0$ at the given finite size -- generically a two-dimensional space, by the exact two-fold degeneracy; it does not include the states whose energies approach $\mathcal{E}_0$ only in the thermodynamic limit.

Let $\rho_0=\Pi_{\mathcal{G}}/\dim \mathcal{G}$ be the normalized projector onto $\mathcal{G}$, and $\langle A\rangle_0=\text{Tr}(A\rho_0)$ the average over the ground state manifold; it is the $T\to0$ limit of the thermal average $\langle A\rangle_T=\text{Tr}(Ae^{-\mathcal{H}/T})/\text{ Tr}\,e^{-\mathcal{H}/T}$. The sector labels at which the minimum is attained form the set $\Lambda_0=\{p:\,\mathcal{E}_0(p)=\mathcal{E}_0\}\subset\{\pm1\}^{L_x}$ of \emph{ground sectors}. Since the ground state within each sector is unique~\cite{You2010a}, $\dim\mathcal{G}=|\Lambda_0|$. Since $\mathcal{E}_0(p)=\mathcal{E}_0(-p)$, $\Lambda_0$ is closed under $p\to-p$, and by Ref.~\onlinecite{You2010a} it contains the two homogeneous sectors, $\mathbf{1}\equiv(+1,\ldots,+1)$ and $\mathbf{-1}\equiv(-1,\ldots,-1)$. Generically $\Lambda_0=\{\pm\mathbf{1}\}$ and $\dim\mathcal{G}=2$. We call $\mathcal{E}_0(p)-\mathcal{E}_0\geq0$ the \emph{sector splitting} of $p$; it vanishes for $p\in\Lambda_0$. The \emph{gap} $\Delta$ always refers to the gap above the ground manifold, $\Delta=\min\big(\text{spec}\,\mathcal{H}\setminus\{\mathcal{E}_0\}\big)-\mathcal{E}_0$; a bound on the sector splitting of $p$ is a bound on $\Delta$ only if $p\notin\Lambda_0$. We denote by $\psi_{\mathbf{1}}$ the ground state of $\mathcal{H}$ in the sector $\mathbf{1}$, which is thus a global ground state, by $\rho_{\mathbf{1}}=|\psi_{\mathbf{1}}\rangle\langle\psi_{\mathbf{1}}|$ its projector, and by $\langle A\rangle_{\mathbf{1}}=\langle\psi_{\mathbf{1}}|A|\psi_{\mathbf{1}}\rangle$; this is the reference state from which the trial states below are built, so that the sector of a trial state is known. By the symmetry $\mathcal{Q}_j$, $\psi_{-\mathbf{1}}=\mathcal{Q}_j\psi_{\mathbf{1}}$ has the same expectation values of all products of $\sigma^z$'s.

Finally, for a set $F$ of columns, $p^{(F)}$ denotes $p$ with the parities of the columns in $F$ flipped (i.e. $p_i\to-p_i$ for $i\in F$). Note that flipping the parity $p_i$ of a column is not the action of the symmetry $\mathcal{P}_i$, which flips the spins of column $i$ but leaves every sector invariant; the parity is flipped by any operator that anticommutes with $\mathcal{P}_i$, for instance a single $\sigma^z_{i,j}$. We define
\begin{equation}\label{eq:column_sum}
  O_F=\prod_{i\in F}\mathcal{M}_i,\quad \text{where}\quad \mathcal{M}_i=\sum_{j=1}^{L_z}\sigma^z_{i,j}.
\end{equation}

\subsection{Correlation inequalities}
\label{sec:ineq}
In terms of the spin operators $S^\mu=\sigma^\mu/2$, the Hamiltonian~(\ref{eq:QC_hamiltonian}) has the form $-\sum_A\big(J^x_A\prod_{\mathbf{r}\in A}S^x_{\mathbf{r}}+J^z_A\prod_{\mathbf{r}\in A}S^z_{\mathbf{r}}\big)$, the sum running over finite sets $A$ of sites, with non-negative couplings $J^x_A=4J_x$ on the horizontal bonds, $J^z_A=4J_z$ on the vertical bonds, and all other couplings zero. For spin-1/2 Hamiltonians of this form, Benassi, Lees and Ueltschi~\cite{Benassi2016} proved that for every temperature $T>0$ and all finite sets $A,B$ of sites $\mathbf{r}=(i,j)$:
\begin{enumerate}
\item[(a)] $\langle\varsigma^z_A\varsigma^z_B\rangle_T\;\geq\;\langle\varsigma^z_A\rangle_T\,\langle\varsigma^z_B\rangle_T$, where $\varsigma^z_A=\prod_{\mathbf{r}\in A}\sigma^z_{\mathbf{r}}$;
\item[(b)] $\langle\varsigma^z_B\rangle_T$ is non-decreasing in every coupling $J^z_A$ and non-increasing in every coupling $J^x_A$.
\end{enumerate}
These are Theorem~1 and Corollary~2 of Ref.~\onlinecite{Benassi2016}, which uses $S^1,S^3$ for $S^x,S^z$. For pairwise interactions the inequalities go back to Refs.~\onlinecite{Gallavotti1971,Suzuki1973,Pearce1979a}; the multi-spin case is needed below only for one auxiliary term. By linearity, (a) extends to $\langle UV\rangle_T\geq\langle U\rangle_T\langle V\rangle_T$ for any $U,V$ that are linear combinations of products of $\sigma^z$'s with non-negative coefficients, and both (a) and (b) survive the limit $T\to0$ at fixed size, so they hold for $\langle\cdot\rangle_0$. Now, expectation values $\langle\cdot\rangle_0$ involve averaging over the entire ground state manifold $\mathcal{G}$.  The same inequalities, however, also hold for $\langle\cdot\rangle_{\mathbf{1}}$, i.e. for the expectation values in the ground state of the sector $\mathbf{1}$. Indeed, $\mathcal{H}_\lambda=\mathcal{H}-\lambda\sum_i\mathcal{P}_i$ with $\lambda>0$ is again of the form above, since $\mathcal{P}_i=2^{L_z}\prod_jS^x_{i,j}$ is a multi-spin $S^x$ coupling with a positive coefficient; and since the $\mathcal{P}_i$ commute with $\mathcal{H}$, the added term leaves every sector ground state unchanged and merely shifts $\mathcal{E}_0(p)$ to $\mathcal{E}_0(p)-\lambda\sum_ip_i$. Since $\mathcal{E}_0(p)\geq\mathcal{E}_0=\mathcal{E}_0(\mathbf{1})$ for every $p$ while $\sum_ip_i<L_x$ for every $p\neq\mathbf{1}$, for any $\lambda>0$ the ground state of $\mathcal{H}_\lambda$ lies in the sector $\mathbf{1}$, so it is $\psi_{\mathbf{1}}$, and it is unique; the $T\to0$ limit of the Gibbs state of $\mathcal{H}_\lambda$ is $\rho_{\mathbf{1}}$, and (a), (b) hold for $\langle\cdot\rangle_{\mathbf{1}}$ (with (b) referring to the couplings of $\mathcal{H}$). These are the only properties of the model used below. A self-contained derivation through the Trotter representation, which exhibits the compass model as a classical Ising system with ferromagnetic couplings in one extra dimension, is given in Appendix~\ref{sec:classical}; that representation also makes it evident why the inequalities require only the non-negativity of the off-diagonal matrix elements of $-\mathcal{H}$ noted above.

\subsection{Facts about the transverse-field Ising chain}
We use the following properties of the chain~(\ref{eq:TFIM}) with uniform field, $h_j=h$, $0<h<J$, and open boundaries.
\begin{enumerate}
\item[(T1)] For $h_j>0$ the finite chain has a unique ground state (Perron--Frobenius in the $\sigma^z$ basis).
\item[(T2)] The chain satisfies the inequalities (a), (b) above, so its correlations are non-increasing under the removal of couplings. In particular, for the chain of $n$ sites, $C_n(j,j')\equiv\langle\sigma^z_j\sigma^z_{j'}\rangle\geq \Gamma_{|j-j'|}$, where $\Gamma_r$ is the end-to-end correlation $\langle\sigma^z_1\sigma^z_{r+1}\rangle$ of the open chain of $r+1$ sites (delete all couplings outside the segment $[j,j']$).
\item[(T3)] $\Gamma_r>0$ for every $r$, and $\Gamma_r\to m_s^2=1-h^2/J^2>0$ as $r\to\infty$, where $m_s$ is the surface magnetization of the semi-infinite chain~\cite{Pfeuty1970,Peschel1984}. Consequently $\gamma_0\equiv\inf_{r\geq1}\Gamma_r>0$.
\item[(T4)] In the infinite chain, $\langle\sigma^z_0\sigma^z_r\rangle\geq m^2=\left(1-h^2/J^2\right)^{1/4}$ for all $r$~\cite{Pfeuty1970,Barouch1971}.
\end{enumerate}
Throughout, $\gamma_0$ and $m^2$ refer to $J=J_z$, $h=2J_x$.

\subsection{Long-range order along the columns}
\label{sec:LRO}

\begin{theorem}
\label{thm-1}
Let $J_z>2J_x$. For every column $i$ and all $j\neq j'$,
\begin{equation}\label{eq:thm1}
  \left\langle\sigma^z_{i,j}\sigma^z_{i,j'}\right\rangle_{\mathbf{1}}\;\geq\;\Gamma_{|j-j'|}\;\geq\;\gamma_0>0 ,
\end{equation}
uniformly in $L_x,L_z$, and the same bound holds for $\langle\cdot\rangle_0$; in any thermodynamic limit of $\langle\cdot\rangle_0$ or $\langle\cdot\rangle_{\mathbf{1}}$ with $j,j'$ in the bulk, $\langle\sigma^z_{i,j}\sigma^z_{i,j'}\rangle\geq m^2=\left(1-4J_x^2/J_z^2\right)^{1/4}$. In particular $\langle \mathcal{M}_i^2\rangle_{\mathbf{1}}\geq L_z+L_z(L_z-1)\gamma_0\geq \gamma_0L_z^2$.
\end{theorem}

\begin{figure}
\includegraphics[width=0.8\columnwidth]{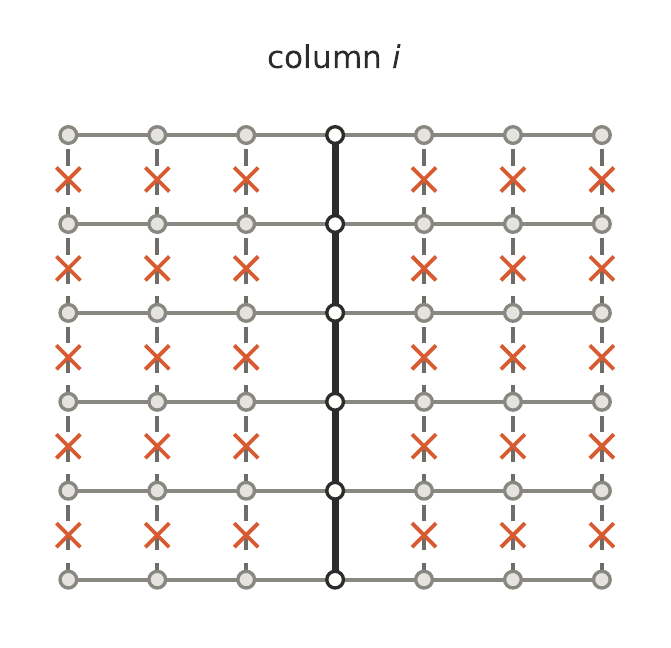}
\caption{The comparison Hamiltonian $\mathcal{H}'$ of Eq.~(\ref{eq:Hprime}): all vertical ($J_z$) bonds off column $i$ are deleted (dashed, crossed), while all horizontal ($J_x$) bonds are kept. Every $\sigma^x_{i',j}$ with $i'\neq i$ then commutes with $\mathcal{H}'$, and column $i$ becomes an Ising chain in the static transverse field $h_j=J_x(\sigma^x_{i-1,j}+\sigma^x_{i+1,j})$. By property (b) of Sec.~\ref{sec:ineq}, deleting the $J_z$ bonds can only lower the $\sigma^z$ correlations along column $i$.}
\label{fig:comparison}
\end{figure}

\paragraph*{Proof.}
We give the argument for $\langle\cdot\rangle_0$ and indicate at the end the modification for $\langle\cdot\rangle_{\mathbf{1}}$. Delete the vertical couplings $J_z$ on every column $i'\neq i$. By property (b), this can only lower the $\sigma^z$ correlations:
\begin{equation}\label{eq:comparison}
  \left\langle\sigma^z_{i,j}\sigma^z_{i,j'}\right\rangle^{\mathcal{H}}_T\;\geq\;\left\langle\sigma^z_{i,j}\sigma^z_{i,j'}\right\rangle^{\mathcal{H}'}_T ,
\end{equation}
where
\begin{equation}\label{eq:Hprime}
  \mathcal{H}'=\mathcal{H}'_i-J_x\!\!\sum_{i'\neq i-1,i}\sum_j\sigma^x_{i',j}\sigma^x_{i'+1,j}
\end{equation}
with $\mathcal{H}'_i$ given by Eq.~(\ref{eq:even_chain}); $\mathcal{H}'$ is illustrated schematically in Fig.~\ref{fig:comparison}.

In $\mathcal{H}'$ every $\sigma^x_{i',j}$ with $i'\neq i$ is conserved, so $\mathcal{H}'$ is block-diagonal in the eigenvalues $\xi_{i',j}=\pm1$ of these operators. In the block labelled by the configuration $\Xi=\{\xi_{i',j}\}_{i'\neq i}$,
\begin{equation}\label{eq:block}
  \mathcal{H}'=\mathcal{H}_\text{TFIM}(\{h_j\})+\mathcal{E}_\text{cl}(\Xi),
\end{equation}
where $h_j=J_x\left(\xi_{i-1,j}+\xi_{i+1,j}\right)$, $\mathcal{H}_\text{TFIM}$ is the chain~(\ref{eq:TFIM}) on column $i$ with $J=J_z$, and $\mathcal{E}_\text{cl}=-J_x\sum \xi_{i',j}\xi_{i'+1,j}$ runs over the horizontal bonds not touching column $i$ (for a boundary column one of the two terms in $h_j$ is absent). $\mathcal{E}_\text{cl}$ is minimized exactly by the configurations that are constant along each row on each side of column $i$; these give $h_j=J_x(a_j+b_j)$ with $a_j,b_j=\pm1$ arbitrary. The ground energy $\mathcal{E}_\text{TF}(\{h_j\})$ of the chain is concave in the $h_j$ (it is the minimum over normalized states $\psi$ of $\langle\psi|\mathcal{H}_\text{ TFIM}|\psi\rangle=-J_z\sum_j\langle\psi|\sigma^z_{i,j}\sigma^z_{i,j+1}|\psi\rangle-\sum_jh_j\langle\psi|\sigma^x_{i,j}|\psi\rangle$, which for fixed $\psi$ is affine in the $h_j$, and a minimum of affine functions is concave) and even in each $h_j$ (rotate site $j$ by $\pi$ about the $z$-axis); hence it is non-increasing in each $|h_j|$. It is in fact strictly decreasing: by the Hellmann--Feynman theorem, $\partial \mathcal{E}_\text{TF}/\partial h_j=-\langle\sigma^x_{i,j}\rangle<0$ for $h_j>0$, the ground state being the Perron--Frobenius vector. Hence $\mathcal{E}_\text{TF}$ is minimized, over all possible field patterns, by $|h_j|=2J_x$ for every $j$, which is attained within the minimizers of $\mathcal{E}_\text{cl}$ (take $a_j=b_j$). Both terms of Eq.~(\ref{eq:block}) are therefore minimized simultaneously, and the ground state manifold of $\mathcal{H}'$ is spanned by the states
\begin{equation}\label{eq:Hprime_gs}
  \big|\Xi\text{ row-constant},\,a_j=b_j\big\rangle\otimes\big|\Phi_\text{TF}(\{h_j\})\big\rangle,
\end{equation}
with $|h_j|=2J_x$ for all $j$.
The signs of the $h_j$ are removed by rotating individual spins of column $i$ by $\pi$ about the $z$-axis, which leaves every $\sigma^z_{i,j}$ invariant; so each state~(\ref{eq:Hprime_gs}) has the $\sigma^z$ correlations of the uniform chain with $J=J_z$, $h=2J_x$, on $L_z$ sites, whose ground state is unique by (T1). Taking $T\to0$ in Eq.~(\ref{eq:comparison}) at fixed size and using (T2), (T3),
\begin{equation}
  \left\langle\sigma^z_{i,j}\sigma^z_{i,j'}\right\rangle_0\;\geq\;C_{L_z}(j,j')\;\geq\;\Gamma_{|j-j'|}\;\geq\;\gamma_0 .
\end{equation}
For a boundary column the field is $|h_j|\le J_x$, and the bound only improves, since by (b) the chain correlations are non-increasing in $h$. Taking $L_z\to\infty$ gives the bound $m^2$ by (T4). The diagonal terms $j=j'$ of $\langle \mathcal{M}_i^2\rangle_{\mathbf{1}}$ equal one, which gives the last statement of the theorem.

For $\left\langle\sigma^z_{i,j}\sigma^z_{i,j'}\right\rangle_{\mathbf{1}}$, repeat the argument for $\mathcal{H}_\lambda$: in the comparison model $\mathcal{H}'_\lambda=\mathcal{H}'-\lambda\sum_{i'}\mathcal{P}_{i'}$ the operators $\mathcal{P}_{i'}$, $i'\neq i$, are the constants $\prod_j\xi_{i',j}$, which are maximized, simultaneously with the minimization of $\mathcal{E}_\text{cl}$ and of $\mathcal{E}_\text{TF}$, by the row-constant configurations with $a_j=b_j$ and $\prod_ja_j=+1$. Furthermore $-\lambda\mathcal{P}_i$ commutes with the chain on column $i$ and favours the parity sector of its Perron--Frobenius ground state, which for $\prod_ja_j=+1$ is $\mathcal{P}_i=+1$ (the rotations removing the signs of the $h_j$ multiply $\mathcal{P}_i$ by $\prod_ja_j$). The ground states of $\mathcal{H}'_\lambda$ are thus again of the form (\ref{eq:Hprime_gs}) with the uniform-chain correlations, and the $T\to0$ limit of Eq.~(\ref{eq:comparison}) for $\mathcal{H}_\lambda$ gives the bound for $\langle\cdot\rangle_{\mathbf{1}}$. $\square$

\paragraph*{Remarks.}
(i) The factor of two in the condition $J_z>2J_x$ comes from the comparison model, not from the inequalities: the bound is saturated by $\mathcal{H}'$ itself, whose ground state is the chain in the static field $2J_x$. Improving it would require retaining the stiffness of the neighbouring columns. Deleting $J_z$ outside a block of $n$ adjacent columns is equally legitimate by property (b) and leaves an $n$-leg strip with $J_x\sigma^x\sigma^x$ rungs and static fields of strength $J_x$ on its two outer legs, whose threshold rises with $n$ towards that of the two-dimensional model (density-matrix renormalization group on strips of length up to $64$ puts it near $0.63J_z$ for $n=2$, $0.72J_z$ for $n=3$ and $0.77J_z$ for $n=4$)\footnote{Open strips of $n$ legs, with the rungs $J_x\sigma^x\sigma^x$ and the static fields $J_x$ on the two outer legs, bond dimension $128$. The threshold is located where the $\sigma^z$ correlation between sites $L/4$ and $3L/4$ of a leg collapses with increasing length $L$; for $n=2$ and $L=64$, for instance, the correlation is $0.66$, $0.45$ and $0.07$ at $J_x/J_z=0.60$, $0.62$ and $0.64$. The quoted values are accurate to about $\pm0.02J_z$.}; but already for $n=2$ the strip is no longer solvable. The isolated two-leg ladder is: its rung parities $\sigma^z_{1,j}\sigma^z_{2,j}$ are conserved and reduce it to a chain with coupling $2J_z$ in the field $J_x$, ordered up to $J_x=2J_z$~\cite{Brzezicki2009,Sur2021}. The static fields of the frozen neighbours do not commute with the rung parities, however, and they polarize both legs along $x$, after which the rung acts as a further field rather than as a stiffness: the same two columns, with the same couplings $J_z$ and $J_x$, remain ordered up to $J_x=2J_z$ when their neighbours are absent, but only up to $J_x\approx0.63J_z$ when they are frozen; with dynamic neighbours the threshold lies in between. The threshold of a comparison model is thus set by what is frozen in it, and going beyond $J_z/2$ requires a proof of order for a quasi-one-dimensional strip in a transverse field, a Peierls-type problem of the kind discussed below. By the self-duality, the same argument gives long-range $\sigma^x$ order along the rows for $J_x>2J_z$. The window $J_x/2\le J_z\le 2J_x$, which contains the transition at $J_x=J_z$, is not covered.\\
(ii) Property (b) shows directly that $\langle\sigma^z_{i,j}\sigma^z_{i,j'}\rangle_0$ is non-increasing in $J_x$ and non-decreasing in $J_z$; hence the column order has a sharp threshold in $J_x/J_z$, which Theorem~\ref{thm-1} locates at or above $1/2$.\\
(iii) The quantum-to-classical inequality of Refs.~\onlinecite{Suzuki1973,Pearce1979b} bounds $\langle\varsigma^z_A\rangle_T$ above by the correlation of the classical Ising model that carries only the $\sigma^z\sigma^z$ couplings, i.e. decoupled classical chains. At any $T>0$ the $\sigma^z$ correlations along a column therefore decay exponentially, a one-line version of the dimensional reduction of Ref.~\onlinecite{Batista2005} for this model.

\subsection{Collapse of the sector energies}
\label{sec:collapse}
We now use the column order to construct, for each set $F$ of columns, trial states in the sectors $p^{(F)}$ whose energy is close to $\mathcal{E}_0$. The construction is the one-dimensional analogue of the Anderson tower of states~\cite{Anderson1952,Horsch1988,Koma1994}, with the column sum $\mathcal{M}_i$ playing the role of the staggered magnetization.

\begin{lemma}
\label{Lemma1}
For any Hermitian operator $O$ and any state $\rho$ supported on $\mathcal{G}$, in particular for $\rho_{\mathbf{1}}$ and $\rho_0$,
\begin{equation}\label{eq:variational_identity}
  \text{Tr}\left(O\mathcal{H}O\rho\right)=\mathcal{E}_0\,\text{Tr}\left(O^2\rho\right)
  +\tfrac12\,\text{Tr}\big(\left[O,\left[\mathcal{H},O\right]\right]\rho\big).
\end{equation}
\end{lemma}
\begin{lemma}
\label{Lemma2}
Let $\mathcal{H}_B=-J_x\sigma^x_{i,j}\sigma^x_{i+1,j}$ be the term of $\mathcal{H}$ on the horizontal bond $B=\langle(i,j),(i+1,j)\rangle$. Then
\begin{eqnarray}\label{eq:commutators}
  \left[\mathcal{H}_B,\mathcal{M}_i\right]&=&2iJ_x\,\sigma^y_{i,j}\sigma^x_{i+1,j},\nonumber\\
  \left[\mathcal{M}_i,\left[\mathcal{H}_B,\mathcal{M}_i\right]\right]&=&-4\mathcal{H}_B .
\end{eqnarray}
All vertical terms of $\mathcal{H}$ commute with every $\mathcal{M}_i$. Moreover $\mathcal{M}_i$ anticommutes with $\mathcal{P}_i$ and commutes with $\mathcal{P}_{i'}$, $i'\neq i$, and with all $\mathcal{Q}_j$, so that $O_F$ maps $\mathcal{V}_p$ into $\mathcal{V}_{p^{(F)}}$.
\end{lemma}

\noindent Lemma~\ref{Lemma1} follows from $\left[O,\left[\mathcal{H},O\right]\right]=2O\mathcal{H}O-O^2\mathcal{H}-\mathcal{H}O^2$ and $\mathcal{H}\rho=\rho\mathcal{H}=\mathcal{E}_0\rho$; Lemma~\ref{Lemma2} is a direct computation with $\left[\sigma^x,\sigma^z\right]=-2i\sigma^y$, $\left[\sigma^z,\sigma^y\right]=-2i\sigma^x$.

\begin{theorem}
\label{thm-2}
Let $J_z>2J_x$ and $\gamma_0L_z^2\geq1$. If $F$ is a set of columns no two of which are adjacent, then
\begin{equation}\label{eq:thm2}
  \mathcal{E}_0\big(\mathbf{1}^{(F)}\big)-\mathcal{E}_0\;\leq\;\frac{4J_x\,|F|}{\gamma_0\,L_z}.
\end{equation}
For an arbitrary set $F$ the same bound holds with $4$ replaced by $C=36$. By the symmetry $\mathcal{E}_0(p)=\mathcal{E}_0(-p)$ the same holds with $\mathbf{1}$ replaced by $-\mathbf{1}$.
\end{theorem}

\paragraph*{Proof.}
Since $O_F^2=\prod_{i\in F}\mathcal{M}_i^2$ is a polynomial in the $\sigma^z$ with non-negative coefficients, property (a) applied to $\rho_{\mathbf{1}}$ and Theorem~\ref{thm-1} give, for every $i\in F$,
\begin{equation}\label{eq:factorization}
  \left\langle O_F^2\right\rangle_{\mathbf{1}}\;\geq\;\left\langle \mathcal{M}_i^2\right\rangle_{\mathbf{1}}\left\langle O_{F\setminus i}^2\right\rangle_{\mathbf{1}}\;\geq\;\gamma_0L_z^2\,\left\langle O_{F\setminus i}^2\right\rangle_{\mathbf{1}} .
\end{equation}
In particular $\langle O_F^2\rangle_{\mathbf{1}}\geq(\gamma_0L_z^2)^{|F|}>0$, so that $\rho'=O_F\rho_{\mathbf{1}}O_F/\text{Tr}(O_F^2\rho_{\mathbf{1}})$ is a normalized state. By Lemma~\ref{Lemma2} it is supported on $\mathcal{V}_{\mathbf{1}^{(F)}}$, hence $\text{ Tr}(\mathcal{H}\rho')\geq\mathcal{E}_0(\mathbf{1}^{(F)})$, and by Lemma~\ref{Lemma1}
\begin{equation}\label{eq:thm2_step}
  \mathcal{E}_0\big(\mathbf{1}^{(F)}\big)-\mathcal{E}_0\;\leq\;\frac{\left|\text{ Tr}\big(\left[O_F,\left[\mathcal{H},O_F\right]\right]\rho_{\mathbf{1}}\big)\right|}{2\left\langle O_F^2\right\rangle_{\mathbf{1}}}.
\end{equation}
Only horizontal bonds contribute to the double commutator. If no two columns of $F$ are adjacent, every bond $B$ touching $F$ has exactly one endpoint in $F$, say in column $i$, and the other outside $F$. Then $\mathcal{H}_B$ commutes with $O_{F\setminus i}$, and since $O_{F\setminus i}$ also commutes with $\mathcal{M}_i$ and with $\left[\mathcal{H}_B,\mathcal{M}_i\right]$,
\begin{multline}
  \left[O_F,\left[\mathcal{H}_B,O_F\right]\right]=\left[\mathcal{M}_i,\left[\mathcal{H}_B,\mathcal{M}_i\right]\right]O_{F\setminus i}^2\\
  =-4\mathcal{H}_B\,O_{F\setminus i}^2 .
\end{multline}
Since $\mathcal{H}_B$ commutes with the positive operator $O_{F\setminus i}^2$,
$\big|\text{Tr}(\mathcal{H}_BO_{F\setminus i}^2\rho_{\mathbf{1}})\big|=\big|\text{Tr}(O_{F\setminus i}\mathcal{H}_BO_{F\setminus i}\rho_{\mathbf{1}})\big|\leq J_x\langle O_{F\setminus i}^2\rangle_{\mathbf{1}}$. Each column touches at most $2L_z$ horizontal bonds (an interior column touches exactly $2L_z$ horizontal bonds whereas the two boundary columns $i=1$ and $i=L_x$ touch $L_z$ bonds each); hence
\begin{equation}
  \left|\text{Tr}\big(\left[O_F,\left[\mathcal{H},O_F\right]\right]\rho_{\mathbf{1}}\big)\right|\;\leq\;8J_xL_z\sum_{i\in F}\left\langle O_{F\setminus i}^2\right\rangle_{\mathbf{1}} .
\end{equation}
Inserting this into Eq.~(\ref{eq:thm2_step}) and using Eq.~(\ref{eq:factorization}) term by term,
\begin{equation}
  \mathcal{E}_0\big(\mathbf{1}^{(F)}\big)-\mathcal{E}_0\;\leq\;\sum_{i\in F}\frac{8J_xL_z\,\langle O_{F\setminus i}^2\rangle_{\mathbf{1}}}{2\gamma_0L_z^2\,\langle O_{F\setminus i}^2\rangle_{\mathbf{1}}}=\frac{4J_x|F|}{\gamma_0L_z}.
\end{equation}
For a general $F$, bonds with both endpoints in $F$ occur. For such a bond $B=\langle(i,j),(i+1,j)\rangle$ write $\mathcal{M}_i=\sigma^z_{i,j}+\mathcal{M}'_i$, where the prime denotes the omission of row $j$. The operator $\mathcal{H}_B$ commutes with $\sigma^z_{i,j}\sigma^z_{i+1,j}$ and with the primed sums, and anticommutes with $\sigma^z_{i,j}$ and $\sigma^z_{i+1,j}$ individually; hence, with $W_j\equiv\sigma^z_{i+1,j}\mathcal{M}'_i+\sigma^z_{i,j}\mathcal{M}'_{i+1}$, one has $[\mathcal{H}_B,\mathcal{M}_i\mathcal{M}_{i+1}]=2\mathcal{H}_BW_j$, and since $W_j$ commutes with $\mathcal{M}_i\mathcal{M}_{i+1}-W_j$,
\begin{equation}
\label{eq:double_comm_prime}
\left[\mathcal{M}_i \mathcal{M}_{i+1},\left[\mathcal{H}_B,\mathcal{M}_i \mathcal{M}_{i+1}\right]\right]
=-4\mathcal{H}_B\,W_j^2 .
\end{equation}
With $R=F\setminus\{i,i+1\}$, $O_R$ commutes with everything in Eq.~(\ref{eq:double_comm_prime}), so $[O_F,[\mathcal{H}_B,O_F]]=-4\mathcal{H}_BO_R^2W_j^2$, and as before $|\text{Tr}(\mathcal{H}_BO_R^2W_j^2\rho_{\mathbf{1}})|\leq J_x\langle O_R^2W_j^2\rangle_{\mathbf{1}}$. The primed sums are eliminated by writing $W_j=\sigma^z_{i+1,j}\mathcal{M}_i+\sigma^z_{i,j}\mathcal{M}_{i+1}-2\sigma^z_{i,j}\sigma^z_{i+1,j}$: since $(a+b+c)^2\leq3(a^2+b^2+c^2)$ for commuting Hermitian $a,b,c$, $W_j^2\leq3\big(\mathcal{M}_i^2+\mathcal{M}_{i+1}^2+4\big)$, and therefore, by Eq.~(\ref{eq:factorization}) applied once to the first two terms and twice to the third (with $\gamma_0L_z^2\geq1$),
\begin{multline}
  \langle O_R^2W_j^2\rangle_{\mathbf{1}}\;\leq\;3\big(\langle O_R^2\mathcal{M}_i^2\rangle_{\mathbf{1}}+\langle O_R^2\mathcal{M}_{i+1}^2\rangle_{\mathbf{1}}+4\langle O_R^2\rangle_{\mathbf{1}}\big)\\
  \leq\;\frac{18\,\langle O_F^2\rangle_{\mathbf{1}}}{\gamma_0L_z^2}.
\end{multline}
A bond with both endpoints in $F$ thus contributes at most $72J_x\langle O_F^2\rangle_{\mathbf{1}}/(\gamma_0L_z^2)$ to the trace in Eq.~(\ref{eq:thm2_step}), while a bond with a single endpoint in $F$ contributes at most $4J_x\langle O_F^2\rangle_{\mathbf{1}}/(\gamma_0L_z^2)$ by the argument above. If $F$ contains $a$ adjacent pairs, there are $aL_z$ bonds of the first kind and at most $2(|F|-a)L_z$ of the second, so that
\begin{equation}
  \mathcal{E}_0\big(\mathbf{1}^{(F)}\big)-\mathcal{E}_0\;\leq\;\frac{(4|F|+32a)\,J_x}{\gamma_0L_z}\;\leq\;\frac{36J_x|F|}{\gamma_0L_z},
\end{equation}
since $a\leq|F|-1$. $\square$

\noindent The same proof with $\rho_0$ in place of $\rho_{\mathbf{1}}$, using Theorem~\ref{thm-1} for $\langle\cdot\rangle_0$, gives $\min_{p\in\Lambda_0}\mathcal{E}_0(p^{(F)})-\mathcal{E}_0\leq CJ_x|F|/(\gamma_0L_z)$, since $O_F\rho_0O_F$ is supported on $\bigoplus_{p\in\Lambda_0}\mathcal{V}_{p^{(F)}}$; this weaker form, which does not identify the sector, is the one that carries over to three dimensions in Sec.~\ref{sec:3D} below.

\begin{corollary}
\label{cor-1}
Let $J_z>2J_x$ and $\gamma_0L_z^2\geq1$.
\begin{enumerate}
\item[(1)] For every $1\leq d<L_x/2$, either all sectors within Hamming distance $d$ of $\pm\mathbf{1}$ belong to $\Lambda_0$, so that $\dim\mathcal{G}\geq2\sum_{k\leq d}\binom{L_x}{k}$, or $\Delta\leq CJ_xd/(\gamma_0L_z)$ ($C=4$ for $d=1$). In particular, if $\mathbf{1}^{(i)}\notin\Lambda_0$ for some column $i$ -- whenever $\Lambda_0=\{\pm\mathbf{1}\}$, and more generally whenever $\dim\mathcal{G}<2(L_x+1)$ -- then $\Delta\leq4J_x/(\gamma_0L_z)$. Thus the ground state cannot be both finitely degenerate and separated from the rest of the spectrum by a size-independent gap. When $L_x/L_z\to0$ the alternative is sharp: either all $2^{L_x}$ sectors are exactly degenerate, or $\Delta\leq CJ_xL_x/(2\gamma_0L_z)\to0$.
\item[(2)] Every $p$ is within Hamming distance $L_x/2$ of $\mathbf{1}$ or $-\mathbf{1}$; hence $\max_p\mathcal{E}_0(p)-\mathcal{E}_0\leq CJ_xL_x/(2\gamma_0L_z)$, and all $2^{L_x}$ sector ground states collapse onto $\mathcal{E}_0$ whenever $L_x/L_z\to0$.
\item[(3)] On lattices of aspect ratio one, $L_x=L_z=L$, every sector obtained from $\pm\mathbf{1}$ by flipping the parities of $k=o(L)$ columns -- at least $\binom{L}{k}$ sectors -- satisfies $\mathcal{E}_0(p)-\mathcal{E}_0\leq CJ_xk/(\gamma_0L)\to0$.
\end{enumerate}
\end{corollary}

\subsection{What is missing for the full $2^{L_x}$ collapse at aspect ratio of order one}
The factor $|F|/L_z$ in Theorem~\ref{thm-2} is inherent in the choice of the trial states. The normalized state $\prod_{i\in F}\big(\mathcal{M}_i/\langle \mathcal{M}_i^2\rangle_{\mathbf{1}}^{1/2}\big)\rho_{\mathbf{1}}(\cdots)$ is a product of single-column ``cat'' states, each of which carries a weight of order $1/L_z$ on excitations of energy $\mathcal{O}(J_x)$, and these errors add. The method therefore proves that a finitely degenerate ground state cannot be gapped, and that the number of asymptotically degenerate states is unbounded, but not the full $2^{L_x}$ collapse when $L_x\sim L_z$.

A trial operator that avoids the additive error is the majority sign of a column, $\Theta_i=\text{sgn}(\mathcal{M}_i)$ with $\text{sgn}(0)=0$. It is Hermitian, $\Theta_i^2=1-\Pi\{\mathcal{M}_i=0\}$, it anticommutes with $\mathcal{P}_i$ and commutes with all other symmetries, so $\Theta_F=\prod_{i\in F}\Theta_i$ maps $\mathcal{V}_p$ into $\mathcal{V}_{p^{(F)}}$ with $\langle\Theta_F^2\rangle_{\mathbf{1}}\geq1-\sum_{i\in F}\langle\Pi\{\mathcal{M}_i=0\}\rangle_{\mathbf{1}}$, without any factor $L_z^{|F|}$. For a bond $B$ touching column $i$ in row $j$, with $U=\sigma^x_{i,j}\sigma^x_{i+1,j}$, one has $U\Theta_iU=\text{sgn}(\mathcal{M}_i-2\sigma^z_{i,j})$, and $\text{sgn}(x)\neq\text{sgn}(x\mp2)$ only for $|x|\leq2$; hence $\left[\mathcal{H}_B,\Theta_F\right]$ and the double commutator vanish on the subspace where $|\mathcal{M}_i|>4$ for both columns $i$ connected by the bond $B$, i.e. they are supported on the union of the two subspaces $\{|\mathcal{M}_i|\leq4\}$. The Cauchy--Schwarz inequality then gives, with $\delta=\max_i\langle\Pi\{|\mathcal{M}_i|\leq4\}\rangle_{\mathbf{1}}$,
\begin{equation}\label{eq:majority}
  \mathcal{E}_0\big(\mathbf{1}^{(F)}\big)-\mathcal{E}_0\;\leq\;\frac{C\,J_x\,|F|\,L_z\,\delta}{1-|F|\,\delta}
\end{equation}
for every $F$ such that $\lvert F\rvert \delta<1$.
Thus, \emph{if} the ground state has exponentially small weight on nearly balanced columns ($|\mathcal{M}_i|\leq4$), $\delta\leq e^{-cL_z}$, all $2^{L_x}$ sectors collapse with a splitting $\mathcal{O}\left(J_xL_xL_ze^{-cL_z}\right)$, for any sequence of lattices satisfying $L_x L_z e^{-cL_z}\to 0$ and with the exponential rate expected from perturbation theory.

The estimate $\delta\leq e^{-cL_z}$ is a large-deviation statement that the correlation inequalities cannot deliver. Property (a) gives $\langle \mathcal{M}_i^{2n}\rangle_{\mathbf{1}}\geq\langle \mathcal{M}_i^{2n}\rangle_\text{TFIM}$ for all $n$, i.e. domination of all even moments by those of the ordered chain, but moment domination does not control the weight of the distribution near zero: the trimodal distribution $P(X=\pm1)=m^2/2$, $P(X=0)=1-m^2$ can dominate every even moment of a bimodal one concentrated near $\pm m$ while putting weight $1-m^2$ at zero. Proving $\delta\leq e^{-cL_z}$ for the compass ground state requires an argument that does not proceed by monotone comparison with a simpler model -- a Peierls-type estimate in space-time for the event that a column is nearly balanced, or direct control of the twisted partition functions $\text{Tr}(\mathcal{P}_ie^{-\mathcal{H}/T})$. For the chain alone the statement is true (it is the ordered phase of the two-dimensional classical Ising model), which supports the expectation that the same large-deviation behaviour holds for the compass ground state, but does not prove it. The same obstacle stands in the way of an exponential, rather than $1/L_z$, bound on the splitting.

\section{Higher spin}
\label{sec:spinS}

The arguments above are not restricted to spin $1/2$. For the spin-$S$ quantum compass model, $\mathcal{H}_S=-\sum\big(J_xS^x_{i,j}S^x_{i+1,j}+J_zS^z_{i,j}S^z_{i,j+1}\big)$, the conserved operators are the $\pi$-rotations of a column about the $x$-axis and of a row about the $z$-axis, $\mathcal{P}_i = e^{-i\pi S L_z}
\prod_je^{i\pi S^x_{i,j}}$ and $\mathcal{Q}_j=e^{-i\pi S L_x} \prod_ie^{i\pi S^z_{i,j}}$. On their common site $e^{i\pi S^x}e^{i\pi S^z}e^{-i\pi S^x}=e^{-i\pi S^z}=(-1)^{2S}e^{i\pi S^z}$, so they anticommute for half-integer $S$ and commute for integer $S$. For half-integer spin the symmetry analysis of Sec.~\ref{sec:model} is unchanged. For integer spin the group is Abelian, its irreducible representations are one-dimensional, and hence any degeneracy is not mandated by the symmetries. Consequently, the ground state is generically unique, as it is in three dimensions with even sides -- see Sec.~\ref{sec:3D} below. Meanwhile, the $2^{L_x}$ sectors $\mathcal{V}_p$ and the operators $\mathcal{M}_i=\sum_jS^z_{i,j}$, which still anticommute with $\mathcal{P}_i$, remain the same. The quasi-degeneracy is then entirely dynamical. The model is stoquastic in the $S^z$ basis for every $S$, since $S^x=(S^++S^-)/2$ has non-negative matrix elements, and the correlation inequalities follow if we decompose higher spins into spin-1/2 ``constituents''~\cite{Griffiths1969b,Simon1973}: writing each spin as $S^\mu=\frac{1}{2}\sum_{a=1}^{2S}\sigma^\mu_a$ turns $\mathcal{H}_S$ into a spin-$1/2$ ferromagnet of the same $\sigma^x\sigma^x$, $\sigma^z\sigma^z$ type (every copy at a site coupled to every copy at its neighbours), to which Appendix~\ref{sec:classical} applies; the Hamiltonian of the constituents commutes with the permutations of the copies at each site, and its Perron--Frobenius ground state, being positive, is permutation symmetric and hence lies in the spin-$S$ subspace. The proof of Theorem~\ref{thm-1} then goes through verbatim, with the comparison chain now a spin-$S$ Ising chain in a static transverse field $|h_j|\leq2SJ_x$, and the only new ingredient is a lower bound on its $S^zS^z$ correlations. The constituent representation provides one. Write $S^z_jS^z_{j'}=\frac14\sum_{a,b}\sigma^z_{j,a}\sigma^z_{j',b}$. The constituent Hamiltonian is invariant under permutations of the copies at each site separately, and so is its unique Perron--Frobenius ground state (in the ground-state blocks of the comparison model every field has its maximal magnitude $|h_j|=2SJ_x\neq0$, exactly as in the proof of Theorem~\ref{thm-1}, and the transverse field then flips each constituent individually, so the off-diagonal part of the chain Hamiltonian is irreducible on the constituent space); hence $\langle\sigma^z_{j,a}\sigma^z_{j',b}\rangle$ takes the same value for all $(2S)^2$ pairs $(a,b)$, including $a=b$. For $a=b$, deleting by property (b) all couplings between different copies leaves $2S$ decoupled spin-$1/2$ chains with coupling $J_z/4$ and field $|h_j|/2\leq SJ_x$, ordered for $J_z>4SJ_x$, whose correlations are at least $\gamma_{1/2}$, the spin-$1/2$ constant of Theorem~\ref{thm-1} at field-to-coupling ratio $4SJ_x/J_z$. (The symmetry step is essential: in the decoupled chains the different-copy correlations vanish, so the deletion alone controls only the $2S$ diagonal terms. Alternatively, each term can be bounded directly by deleting all couplings except a path from $(j,a)$ to $(j',b)$ through a single cross-copy bond, which again leaves a spin-$1/2$ chain of the same parameters.) Hence $\langle S^z_jS^z_{j'}\rangle\geq\frac14(2S)^2\gamma_{1/2}=S^2\gamma_{1/2}$, i.e. $m^2=(1-16S^2J_x^2/J_z^2)^{1/4}$ in the thermodynamic limit. Theorem~\ref{thm-2} and its $|F|$-column version are unchanged in form, since $\|[\mathcal{M}_i,[\mathcal{H}_S,\mathcal{M}_i]]\|\leq2J_xL_zS^2$ and $\langle\mathcal{M}_i^2\rangle_{\mathbf{1}}\geq\gamma S^2L_z^2$, so the factors of $S^2$ cancel (with the phase convention above, $\mathcal{P}_i=\prod_{j,a}\sigma^x_{i,j,a}$ exactly in the constituents, so the sector-selecting term is again of the allowed form). Similarly, Eq.~(\ref{eq:majority}) carries over with an $S$-dependent constant. All results therefore hold for spin $S$ with the condition $J_z>2J_x$ replaced by $J_z > 4SJ_x$ in the hypothesis and $\gamma_0\to\gamma_{1/2}(4SJ_x/J_z)$ in the constants, for half-integer spin with the exact two-fold degeneracy and for integer spin without it. The condition $J_z>4SJ_x$ is far from optimal: it predicts a range of $J_x/J_z$ shrinking with $S$, whereas the true condition should approach $J_x<J_z$ as $S\to\infty$ -- the classical compass model simply selects its stronger axis. This is an artefact of the single spin-1/2 copy comparison; it discards the ferromagnetic help of the other $2S-1$ copies, whose effect is to raise the critical field of the spin-$S$ chain towards its classical value $2SJ_z$. Exact diagonalization of the spin-$1$ model at $J_x=0.9J_z$ on $3\times4$ sites with open boundaries still shows column correlations above $0.6$ and the eight-state tower, of width $0.018J_z$, separated from the rest of the spectrum by $0.30J_z$. A rigorous proof of long-range order in the spin-$S$ transverse-field Ising chain up to its numerically known critical field would remove this discrepancy; the rest of the argument does not depend on it. The spin-$1$ compass model on the square lattice has recently been considered in Ref.~\onlinecite{Pandey2026}, with the bilinear couplings supplemented by biquadratic ones, $\cos\theta\sum S^\mu S^\mu+\sin\theta\sum(S^\mu S^\mu)^2$ on bonds of type $\mu$; the conserved line charges used there, $\prod_je^{i\pi S^x_{i,j}}$ along columns and $\prod_ie^{i\pi S^y_{i,j}}$ along rows for $x$- and $y$-bonds, and the resulting $2^{L_x+L_y}$ mutually commuting sectors are those of the preceding paragraph. Exact ground states are obtained there for $\pi/4\leq\theta\leq3\pi/4$, where the biquadratic term dominates and the ground states in the interior of that interval are frozen product states whereas the endpoints are Rokhsar--Kivelson points with equal-amplitude states associated with configuration-graph components.  Meanwhile, the bilinear model is left open; the exact diagonalization reported there finds a non-degenerate ground state for $\theta<\pi/4$, including the bilinear point, in agreement with the symmetry count above. The correlation inequalities of Appendix~\ref{sec:classical} extend to a biquadratic term of ferromagnetic sign, $-(S^xS^x)^2$ on the horizontal and $-(S^zS^z)^2$ on the vertical bonds, since in the constituent representation these are sums of products of $\sigma^x$'s, respectively $\sigma^z$'s, with positive coefficients, which is the form covered by properties (a) and (b); this is the sign opposite to the solvable interval of Ref.~\onlinecite{Pandey2026}, whose ground states are the highest states of the ferromagnetic model, so the two sets of results do not overlap.

\section{Three-dimensional compass model}
\label{sec:3D}

The tower-of-states step, but not the column order, carries over to the three-dimensional compass model~\cite{Kugel1982,Nussinov2015},
\begin{equation}\label{eq:3D}
  \mathcal{H}_{\text{3D}}=-\sum_{\mathbf{r}}\Big(J_x\sigma^x_{\mathbf{r}}\sigma^x_{\mathbf{r}+\hat{x}}
  +J_y\sigma^y_{\mathbf{r}}\sigma^y_{\mathbf{r}+\hat{y}}
  +J_z\sigma^z_{\mathbf{r}}\sigma^z_{\mathbf{r}+\hat{z}}\Big)
\end{equation}
on an $L_x\times L_y\times L_z$ cubic lattice with open boundaries, where $\mathbf{r}=(i,j,k)\equiv (\mathbf{c},k)$ with $\mathbf{c}=(i,j)$ labelling $z$-columns. The model has no line symmetries: the only conserved operators of the type (\ref{eq:Px}) are the planar ones, $\mathcal{P}^x_i=\prod_{j,k}\sigma^x_{(i,j,k)}$, $\mathcal{P}^y_j=\prod_{i,k}\sigma^y_{(i,j,k)}$, $\mathcal{P}^z_k=\prod_{i,j}\sigma^z_{(i,j,k)}$, one for each lattice plane~\cite{Nussinov2005,Nussinov2015}. Two planes of different orientation intersect along a line, so the corresponding operators commute or anticommute according to whether that line has even or odd length; for even $L_x,L_y,L_z$ they all commute, and the exact degeneracy forced by symmetry is then one (two if one side is odd), in contrast to the two-dimensional case, where $\mathcal{E}_0(p)=\mathcal{E}_0(-p)$ holds exactly. Degenerate perturbation theory in $J_x,J_y\ll J_z$ again connects distinct column configurations only at order $L_z$, so a quasi-degenerate manifold of column states, split by $\mathcal{O}\big((J_\perp/J_z)^{L_z}\big)$, is expected exactly as in two dimensions.

With $\mathcal{M}_\mathbf{c}=\sum_k\sigma^z_{(\mathbf{c},k)}$, Lemmas~\ref{Lemma1} and \ref{Lemma2} hold verbatim: the vertical terms commute with $\mathcal{M}_\mathbf{c}$, each transverse bond $B$ attached to the column satisfies $[\mathcal{M}_\mathbf{c},[\mathcal{H}_B,\mathcal{M}_\mathbf{c}]]=-4\mathcal{H}_B$ (the $\sigma^y\sigma^y$ bonds exactly as the $\sigma^x\sigma^x$ ones), and $\mathcal{M}_\mathbf{c}$ anticommutes with the two planar operators $\mathcal{P}^x_i$, $\mathcal{P}^y_j$ through the column $\mathbf{c}=(i,j)$ while commuting with all others, so that it maps a joint eigenspace of the planar operators to a different one. Repeating the proof of Theorem~\ref{thm-2} for a single column (where the factorization (\ref{eq:factorization}) is not needed) gives:

\begin{corollary}
\label{cor-3D}
Let $L_x,L_y,L_z$ be even, let $\Lambda_0$ be the set of joint eigenvalues $p$ of the planar operators in which $\mathcal{H}_\text{3D}$ attains its ground-state energy $\mathcal{E}_0$, and let $p^{(\mathbf{c})}$ denote $p$ with the parities of the two planes through column $\mathbf{c}$ flipped. If for some column $\mathbf{c}$ the ground-state average satisfies $\langle \mathcal{M}_\mathbf{c}^2\rangle_0\geq\gamma L_z^2$ with $\gamma>0$ independent of the size, then
\begin{equation}\label{eq:cor3D}
  \min_{p\in \Lambda_0}\mathcal{E}_0\big(p^{(\mathbf{c})}\big)-\mathcal{E}_0
  \;\leq\;\frac{4\sqrt{J_x^2+J_y^2}}{\gamma\,L_z}\,.
\end{equation}
In particular, column order along $z$, in the sense of a uniform lower bound $\langle\sigma^z_{(\mathbf{c},k)}\sigma^z_{(\mathbf{c},k')}\rangle_0\geq\gamma$, implies that the gap above the ground manifold of $\mathcal{H}_{\text{3D}}$ closes as $L_z\to\infty$ (unless $p^{(\mathbf{c})}\in \Lambda_0$ for some $p\in \Lambda_0$, i.e. unless flipping the two planes through $\mathbf{c}$ maps some ground sector onto another ground sector, in which case the bound (\ref{eq:cor3D}) is trivially satisfied by an exact degeneracy).
\end{corollary}

\noindent The constant comes from the four transverse bonds per site instead of two: grouping them by site, $K_k=-\sigma^x_{(\mathbf{c},k)}A_k-\sigma^y_{(\mathbf{c},k)}B_k$ with $A_k=J_x(\sigma^x_{\mathbf{r}-\hat x}+\sigma^x_{\mathbf{r}+\hat x})$ and $B_k=J_y(\sigma^y_{\mathbf{r}-\hat y}+\sigma^y_{\mathbf{r}+\hat y})$ at $\mathbf{r}=(\mathbf{c},k)$, one has $[\mathcal{M}_\mathbf{c},[K_k,\mathcal{M}_\mathbf{c}]]=-4K_k$ and, since $\sigma^x$ and $\sigma^y$ anticommute, $K_k^2=A_k^2+B_k^2\leq4(J_x^2+J_y^2)$, so the fields of the two bond types add in quadrature and $\left|\text{Tr}([\mathcal{M}_\mathbf{c},[\mathcal{H}_{\text{3D}},\mathcal{M}_\mathbf{c}]]\rho_0)\right|\leq8L_z\sqrt{J_x^2+J_y^2}$; for $J_y=0$ this is the constant of Theorem~\ref{thm-2}. For odd sides the same statement holds with the labels taken from a maximal commuting subfamily of the planar operators.

What does \emph{not} carry over is Theorem~\ref{thm-1}, and with it any rigorous input for the hypothesis of Corollary~\ref{cor-3D}. In the $\sigma^z$ basis the $y$-bonds read $-J_y\sigma^y\sigma^y=-J_y(\sigma^+\sigma^-+\sigma^-\sigma^+)+J_y(\sigma^+\sigma^++\sigma^-\sigma^-)$: the pair term has the sign opposite to that of the $x$-bonds. No product basis repairs this. A product basis is a site-dependent rotation $R_{\mathbf{r}}$, in which a bond of type $\mu$ becomes $-J_\mu(\mathbf{a}\cdot\boldsymbol{\sigma}_{\mathbf{r}})(\mathbf{b}\cdot\boldsymbol{\sigma}_{\mathbf{r}'})$ with $\mathbf{a}=R_{\mathbf{r}}\mathbf{e}_\mu$, $\mathbf{b}=R_{\mathbf{r}'}\mathbf{e}_\mu$. Its two-spin-flip elements, to which no other bond contributes, are proportional to $\alpha\beta$ and $\alpha^*\beta$, where $\alpha = a_x+ia_y$ and $\beta = b_x+ib_y$. They are non-positive only if $\alpha=0$ or $\beta = 0$ or else if $a_y=b_y=0$ and $a_xb_x\geq0$. Its one-spin-flip elements at $\mathbf{r}$ are proportional to $(a_x+ia_y)\,s_{\mathbf{r}'}b_z$ with the neighbour's state $s_{\mathbf{r}'}=\pm1$ chosen freely, so they must vanish, requiring $\alpha b_z=0$ and $\beta a_z=0$. Satisfying this set of conditions entails either $\alpha = \beta = 0$ ($\mathbf{a}, \mathbf{b}\parallel \mathbf{e}_z$) or $a_y=a_z=b_y=b_z=0$ ($\mathbf{a}, \mathbf{b}\parallel \mathbf{e}_x$) with $a_xb_x\geq0$.
Hence in a stoquastic product basis every bond has both its vectors along the local $\pm\mathbf{e}_z$ or both along the local $\pm\mathbf{e}_x$ with equal signs; but the three bond directions at a site, $R_{\mathbf{r}}\mathbf{e}_x$, $R_{\mathbf{r}}\mathbf{e}_y$, $R_{\mathbf{r}}\mathbf{e}_z$, are mutually orthogonal and cannot all lie on two axes. (For two bond types, as in two dimensions, they can, which is why the $\sigma^z$ basis works there; for the general question of curing sign problems by local basis changes see Ref.~\onlinecite{Klassen2019}.) The matrix elements of $-\mathcal{H}_\text{3D}$ therefore cannot be made non-negative in any product basis -- the sign problem that confines Monte Carlo studies to the classical version of the model~\cite{Gerlach2015} -- so neither the correlation inequalities (a), (b) nor the Perron--Frobenius argument of Ref.~\onlinecite{You2010a} are available. The frozen-neighbour picture of Eq.~(\ref{eq:transverse_field_chain}) still suggests order along the columns for $J_z>2\sqrt{J_x^2+J_y^2}$ (the field of four static neighbours can be rotated, site by site, into a single transverse direction of magnitude at most $2\sqrt{J_x^2+J_y^2}$), and exact diagonalization of small clusters is consistent with it, but we see no way to make this rigorous. The honest summary is thus that in three dimensions line order at $T=0$ is a sufficient condition for the ground state not to be both non-degenerate and gapped, while the line order itself remains a conjecture.

We note finally one qualitative difference that the sign structure produces. Within degenerate perturbation theory about $J_x=J_y=0$, where the unperturbed ground states are the $2^{L_xL_y}$ configurations of fully polarized columns labelled by $\tau^z_\mathbf{c}=\pm1$, the four bond terms around a plaquette of a single $z$-layer can be applied in succession to return to the initial configuration, which is impossible within a row in two dimensions. Summing over the $24$ orderings of the four bonds (the sixteen in which consecutive bonds share a site cancel pairwise, while the eight in which the two parallel bonds act consecutively add up; in an interior layer each flipped spin breaks two vertical bonds, so the intermediate energies are $8J_z$, $16J_z$, $8J_z$, while in the two end layers they are $4J_z$, $8J_z$, $4J_z$), and over the layers, gives in fourth order the diagonal term
\begin{equation}\label{eq:plaquette}
  \mathcal{H}^{(4)}_\text{eff}=-\frac{J_x^2J_y^2\,(L_z+14)}{128J_z^3}\sum_{\square}\prod_{\mathbf{c}\in\square}\tau^z_\mathbf{c}
\end{equation}
in the column signs, where $L_z+14=(L_z-2)+2\times8$ counts the $L_z-2$ interior layers and the two end layers with their eightfold larger weight; in the bulk the plaquette field is $J_x^2J_y^2/(128J_z^3)$ per layer. It favours the configurations with $\prod_\square\tau^z_\mathbf{c}=+1$ on every plaquette, i.e. $\tau^z_{(i,j)}=u_iv_j$ with arbitrary sign vectors $u\in\{\pm1\}^{L_x}$, $v\in\{\pm1\}^{L_y}$ (the pattern is unchanged under $u\to-u$, $v\to-v$) -- these are precisely the configurations obtained from the uniform one by reversing any set of rows and columns of the lattice of columns, i.e. by applying planar symmetries, so there is one of them in each of the $2^{L_x+L_y-1}$ sectors -- and pushes every other column configuration up by an energy growing linearly with $L_z$. The plaquette term~(\ref{eq:plaquette}) is the Xu--Moore model~\cite{Xu2004,Nussinov2005} at zero transverse field, with the planar symmetries of $\mathcal{H}_{\text{3D}}$ in the role of its line symmetries (products of $\tau^x_\mathbf{c}$ along a row or a column of the lattice of columns), and the $2^{L_x+L_y-1}$ configurations $u_iv_j$ are its ground states. In the plaquette variables $\prod_{\mathbf{c}\in\square}\tau^z_\mathbf{c}=\pm1$, which are independent, Eq.~(\ref{eq:plaquette}) is a collection of free two-level systems -- the structure of decoupled classical Ising chains written in terms of their bond variables, which is indeed what the Xu--Moore model at $h=0$ is dual to~\cite{Nussinov2005}, i.e. the compass model with one coupling switched off. At this order the column dynamics of the three-dimensional quantum model is thus governed by an effectively one-dimensional classical problem, a reduction by two dimensions rather than one. The higher even orders below $L_z$ do not change this: every diagonal term arises from closed walks of bond applications within a layer, or within several consecutive layers when the walks are coupled through the energy denominators (flipped spins at adjacent heights of the same column change the domain-wall cost), and the sign it carries is the product of the plaquette variables $\prod_{\mathbf{c}\in\square}\tau^z_\mathbf{c}$ enclosed by the walks in each layer, so the diagonal effective Hamiltonian is, to all orders below $L_z$, a function of these plaquette variables alone, in which Eq.~(\ref{eq:plaquette}) acts as a uniform field. The couplings between plaquettes are not all of the same sign -- for an interior layer we find $-3.6\times10^{-4}\,J^6/J_z^5$ for two plaquettes sharing an edge but $+4.3\times10^{-5}\,J^8/J_z^7$ for two sharing a corner, with $J_x=J_y=J$ (the end layers give the same series with $J_z\to J_z/2$) -- but each is smaller than the field $J^4/(128J_z^3)$ by at least $(J_\perp/J_z)^2$, and since coupling two widely separated plaquettes requires walks whose length grows with their separation, the perturbative structure suggests exponentially decaying effective couplings at sufficiently small $J_\perp/J_z$. Thus one expects the flux-free assignment to remain the unique minimum for $J_\perp/J_z$ below a size-independent threshold -- within the perturbation series, whose convergence uniformly in the system size is not claimed, here or elsewhere in this section -- and the ground manifold to remain the family $u_iv_j$. The quasi-degenerate manifold in three dimensions is therefore expected to be of size $2^{L_x+L_y-1}$ rather than $2^{L_xL_y}$ (exponential in $L^{2}$ for an $L^3$ lattice, cf. Ref.~\onlinecite{Nussinov2015}), and it is resolved completely by the planar symmetry labels, exactly as the $2^{L_x}$ manifold is resolved by the $\mathcal{P}_i$ in two dimensions. The terms that connect different column configurations, of order $(J_\perp/J_z)^{L_z}$, reverse pairs of adjacent columns and take a ground state of the plaquette term out of its ground manifold; two configurations $u_iv_j$ are connected only by reversing an entire row or column of the lattice of columns, i.e. at order $L_yL_z$ or $L_xL_z$. Within perturbation theory the splitting of the $2^{L_x+L_y-1}$ states is thus of order $(J_\perp/J_z)^{L_yL_z}$, exponentially small in an area rather than in a length -- the dynamical counterpart of the symmetries being planar. We have checked the coefficient of Eq.~(\ref{eq:plaquette}), including its boundary term, by exact evaluation of the fourth-order degenerate-perturbation term on open $2\times2\times L_z$ clusters with $L_z\le5$, and the higher-order couplings against the exact ground energies of single layers of up to $3\times3$ columns for all flux assignments.

\section{Conclusions}
\label{sec:conclusion}

In this paper we have addressed a long-standing discrepancy between what was widely believed about the ground-state degeneracy of the quantum compass model, on the strength of perturbative arguments and numerical studies, and what had been established rigorously, or even analytically: the symmetries of the model guarantee only a two-fold factor in the degeneracy of every level, while the $2^L$-fold quasi-degeneracy of the ground state is a dynamical effect that exists only in the thermodynamic limit. In the regime $J_z>2J_x$ we have proved a rigorous lower bound on the $\sigma^z$ order along every column of the square lattice (Theorem~\ref{thm-1}), to our knowledge the first rigorous statement about the spin correlations of this model. Its proof rests on two ingredients, the Griffiths--Ginibre correlation inequalities, available because the model is stoquastic in the $\sigma^z$ basis, and an exactly solvable comparison model, the Ising chain in a static transverse field of strength $2J_x$, which is the worst case of what the neighbouring columns can do. The column order in turn enables a tower-of-states argument (Theorem~\ref{thm-2}), which bounds the energy of any sector differing from the homogeneous ground sector in $k$ column parities by $CJ_xk/L_z$. This proves that the ground state cannot be both finitely degenerate and separated from the rest of the spectrum by a size-independent gap, that all $2^{L_x}$ sectors collapse onto the ground state on lattices with $L_x\ll L_z$, and that on lattices with the aspect ratio of order one superpolynomially many states -- the $\binom{L}{k}$ sectors with growing $k=o(L)$ -- collapse, with exponentially many of them within any fixed energy window.

Our proof falls short of the full $2^L$ count on $L\times L$ lattices, and it does not cover the whole range $J_z>J_x$ in which the column order is expected. The two limitations are of a different nature. The former is a limitation of the trial states: the errors of the single-column cat states add up, and removing them requires one additional estimate, Eq.~(\ref{eq:majority}), namely that the ground state has exponentially small weight on nearly balanced columns. We have identified this large-deviation estimate as the missing ingredient, shown why the monotone correlation inequalities cannot deliver it, and indicated the kind of argument that could, a Peierls-type estimate in space-time that bypasses the monotone comparison; it would at the same time replace the $1/L_z$ bound on the splitting by the exponential one expected from perturbation theory. The latter limitation, the condition $J_z>2J_x$, comes from the solvable comparison model, not from the inequalities: comparison models that retain several dynamic columns push the threshold towards $J_z$, but they are no longer solvable, and the window $J_x/2\leq J_z\leq2J_x$ around the self-dual point, where the directional transition takes place, would require a proof of order for a strip in a transverse field -- again a Peierls-type problem.

Finally, we have discussed what carries over to related models. For higher spin the argument goes through unchanged, with $2J_x$ replaced by $4SJ_x$, the one qualitative difference being that for integer spin the line symmetries commute and the exact two-fold degeneracy disappears, leaving a purely dynamical quasi-degeneracy. In three dimensions the tower-of-states step survives, so that order along the columns excludes a non-degenerate gapped ground state, but the column order itself remains a conjecture, because the model is no longer stoquastic in any product basis and the correlation inequalities are lost; perturbation theory predicts there a Xu--Moore plaquette term, a quasi-degenerate manifold of $2^{L_x+L_y-1}$ states resolved by the planar symmetries, and a splitting exponentially small in an area rather than in a length. The common lesson of the two- and three-dimensional cases is that the exact degeneracies enforced by the subsystem symmetries and the quasi-degeneracies generated by the dynamics are distinct objects, which the literature has not always kept apart (see Ref.~\onlinecite{Nussinov2023} for the unconventionally terminated geometries in which the symmetries alone do enforce an exponential degeneracy); the present results make the distinction rigorous in the one case where the tools exist.

\acknowledgments The author is grateful to Beno\^{i}t Dou\c{c}ot, Zohar Nussinov and Frank Pollmann for valuable discussions during various stages of this project.

\paragraph*{AI Use Disclosure:} Claude by Anthropic (Fable 5.1)
was used to assist with improving and validating the proof, whose original idea belongs to the author, as well as numerical checks, literature review, generating a figure and language editing. ChatGPT (5.6 Sol) was used for proof-reading and validating the final draft.
All AI-assisted material was reviewed, verified and revised by the author, who takes full responsibility for the content.

\appendix
\section{Parity splitting of the transverse-field Ising chain with non-uniform fields}
\label{sec:TFIM}

Consider the Ising chain in a site-dependent transverse field,
\begin{equation}\label{eq:TFIM}
  \mathcal{H}_\text{TFIM}= - J \sum_{j=1}^{L-1} \sigma^z_{j} \sigma^z_{j+1}
  - \sum_{j=1}^{L} h_j \sigma^x_{j},
\end{equation}
with open boundaries, uniform coupling $J>0$, and $b_j\equiv h_j/J$, $|b_j|<1$. The parity $\mathcal{P}=\prod_{j=1}^L\sigma^x_j$ commutes with $\mathcal{H}_\text{TFIM}$; denote by $\mathcal{E}^{\pm}_1\leq\mathcal{E}^{\pm}_2\leq\ldots$ the eigenvalues of $\mathcal{H}_\text{TFIM}$ in the sectors $\mathcal{P}=\pm1$, each listed in increasing order with multiplicity.

\begin{lemma}
\label{Lemma3} For every $n$,
\begin{equation}
    \label{eq:spectral_bound}
    \left|\mathcal{E}_{n}^{-}-\mathcal{E}_{n}^{+}\right|
    \;\leq\;
    \frac{2J\prod_{k=1}^{L} |b_k|}{\sqrt{\sum_{j=1}^{L} \prod_{k=1}^{j-1} b_k^2}}
    \;\leq\; 2J\prod_{k=1}^{L} |b_k| .
\end{equation}
If $b_k=0$ for some $k$, the two sectors have identical spectra. In particular, if $|h_j|=h<J$ for all $j$, then $\left|\mathcal{E}_{n}^{-}-\mathcal{E}_{n}^{+}\right|\leq 2J e^{-\lambda L}$ with $\lambda=\ln(J/h)$, uniformly in $n$.
\end{lemma}

The content of Lemma~\ref{Lemma3} is a bound on the energy of the Majorana zero mode of the chain; since the chain is a free-fermion system, the pairing of the two sectors is in fact exact level by level, with a splitting equal to that energy for every $n$. We give a direct proof that does not rely on the solvability of the model.

\paragraph*{Proof.}
Introduce two Majorana operators per site by a Jordan--Wigner transformation,
\begin{equation}
    \label{eq:JW}
\eta_i = \sigma^y_i \prod_{j<i}\sigma^x_j,
\qquad
\zeta_i = \sigma^z_i \prod_{j<i}\sigma^x_j,
\end{equation}
which satisfy $\left\{\eta_i, \zeta_j\right\} =0$, $\left\{\eta_i, \eta_j\right\} =\left\{\zeta_i, \zeta_j\right\} = 2 \delta_{ij}$, so that $\eta_i^2=\zeta_i^2=1$. One checks that $\sigma_i^x = -i\eta_i\zeta_i$ and $\sigma^z_i\sigma^z_{i+1}= i \eta_i\zeta_{i+1}$, hence
\begin{equation}
\label{eq:Majorana_TFIM}
    \mathcal{H}_\text{TFIM}
  = J \left( \sum_{j=1}^{L-1}i \zeta_{j+1}\eta_{j}
  + \sum_{j=1}^{L} i b_j \eta_j\zeta_j\right),
\end{equation}
and $\mathcal{P}=\prod_{j=1}^{L}\left( -i\eta_j\zeta_j\right)$. Let $l=\min\{k:\,b_k=0\}$ if some field vanishes and $l=L$ otherwise, and define the left end mode
\begin{equation}
    \label{eq:end_Majorana_1}
\chi = \frac{1}{\sqrt{N}}\sum_{j=1}^{l} c_j\,\zeta_j ,
\qquad c_j=\prod_{k=1}^{j-1} b_k ,\quad N=\sum_{j=1}^{l} c_j^2 ,
\end{equation}
with $c_1=1$. The operator $\chi$ is Hermitian, $\chi^2=1$, and it anticommutes with $\mathcal{P}$. Using $\left[\zeta_j, i\zeta_{j}\eta_{j-1}\right]=2i\eta_{j-1}$ and $\left[\zeta_j, i\eta_j\zeta_j\right]=-2i\eta_j$ one finds
\begin{multline}
\label{eq:commutator_1}
  \left[\chi,\mathcal{H}_\text{TFIM}\right]
  = -\frac{2iJ}{\sqrt{N}}\left(\sum_{j=1}^{l} c_j b_j\,\eta_j-\sum_{j=2}^{l} c_j\,\eta_{j-1}\right)\\
  = -\frac{2iJ}{\sqrt{N}}\, c_l b_l\, \eta_l
  = -\frac{2iJ}{\sqrt{N}}\Big(\prod_{k=1}^{l} b_k\Big)\eta_l ,
\end{multline}
since $c_jb_j=c_{j+1}$ cancels all interior terms. If $b_l=0$ the commutator vanishes: $\chi$ is an exact zero mode (a strong zero mode in the terminology of Ref.~\onlinecite{Fendley2016}), and since it is a unitary map between the two parity sectors that commutes with the Hamiltonian, the sectors have identical spectra. Otherwise $\left\|\left[\chi,\mathcal{H}_\text{TFIM}\right]\right\|=2J\prod_{k=1}^{L}|b_k|/\sqrt{N}$, with $N\geq c_1^2=1$.

To pass from the commutator to the spectra, note that $\chi$ maps the sector $\mathcal{P}=+1$ unitarily onto the sector $\mathcal{P}=-1$, so that $\mathcal{H}_\text{TFIM}$ restricted to the odd sector is unitarily equivalent to $\chi\mathcal{H}_\text{TFIM}\chi$ restricted to the even sector. The latter operator differs from $\mathcal{H}_\text{TFIM}$ restricted to the even sector by $\chi\left[\mathcal{H}_\text{TFIM},\chi\right]$, whose norm equals $\left\|\left[\chi,\mathcal{H}_\text{TFIM}\right]\right\|$. By Weyl's inequality for the eigenvalues of Hermitian matrices~\cite{Bhatia1997}, the $n$-th eigenvalues of two Hermitian operators differ by at most the norm of their difference; this gives Eq.~(\ref{eq:spectral_bound}) for every $n$. (The variational estimate $\mathcal{E}^-_1\leq\langle 1,+|\chi\mathcal{H}_\text{TFIM}\chi|1,+\rangle$ gives the same bound for the lowest level only.) $\square$

In the application to the compass model, $J=J_z$ and $b_k\in\{0,\pm 2J_x/J_z\}$, so that for $J_z>2J_x$ the sectors of every conditional chain~(\ref{eq:transverse_field_chain}) are either exactly degenerate or split by at most $2J_z\left(2J_x/J_z\right)^{L_z}$, uniformly in the level index and in the configuration of the neighbouring columns.

\section{Classical representation and correlation inequalities}
\label{sec:classical}

Properties (a) and (b) can be read off a classical representation of the compass model, which is Gallavotti's route to the Griffiths inequalities for the XY model~\cite{Gallavotti1971} and Ginibre's for the transverse-field Ising model~\cite{Ginibre1969}. We sketch it for completeness. Write $\mathcal{H}=\mathcal{H}_z+\mathcal{H}_x$ with $\mathcal{H}_z$ the vertical and $\mathcal{H}_x$ the horizontal terms, and let $\epsilon=\beta/M$ with $\beta=1/T$. By the Trotter product formula~\cite{Trotter1959,Suzuki1976},
\begin{equation}\label{eq:trotter}
  \text{Tr}\,e^{-\beta\mathcal{H}}=\lim_{M\to\infty}\sum_{\{s^{(\tau)}\}}\prod_{\tau=0}^{M-1}\big\langle s^{(\tau+1)}\big|e^{-\epsilon\mathcal{H}_z}e^{-\epsilon\mathcal{H}_x}\big|s^{(\tau)}\big\rangle ,
\end{equation}
with $s^{(M)}=s^{(0)}$ and $|s\rangle$ the $\sigma^z$ product basis. All horizontal terms commute with one another, so $e^{-\epsilon\mathcal{H}_x}=\prod_Be^{\epsilon J_x\sigma^x\sigma^x}$ exactly, and no splitting into sublattices is needed. The factor $e^{-\epsilon\mathcal{H}_z}$ is diagonal and equals $\exp\big(\epsilon J_z\sum_{i,j}s^{(\tau)}_{i,j}s^{(\tau)}_{i,j+1}\big)$, a ferromagnetic coupling within each time slice. For the off-diagonal factor, use $(\sigma^x\sigma^x)^2=1$ to write $e^{\epsilon J_x\sigma^x_1\sigma^x_2}=\cosh(\epsilon J_x)+\sinh(\epsilon J_x)\,\sigma^x_1\sigma^x_2$ for each bond, and introduce for every horizontal bond $B$ and every time step a classical variable $\nu_B=\pm1$ recording which of the two terms is selected ($\nu_B=-1$: both spins of the bond flip between the slices, with weight $\sinh\epsilon J_x$; $\nu_B=+1$: neither flips, with weight $\cosh\epsilon J_x$). Then
\begin{equation}\label{eq:bond_variables}
  \big\langle s'\big|e^{-\epsilon\mathcal{H}_x}\big|s\big\rangle=\sum_{\{\nu_B\}}\prod_Be^{K\nu_B}\,\Omega(s,s',\nu),
\end{equation}
\begin{equation}\label{eq:constraint}
  \Omega(s,s',\nu)=\prod_{i,j}\frac12\Big(1+s_{i,j}s'_{i,j}\prod_{B\ni(i,j)}\nu_B\Big),
\end{equation}
up to a constant, with $e^{\pm K}=\left(\cosh\epsilon J_x/\sinh\epsilon J_x\right)^{\pm1/2}$. The first factor is a positive field $K>0$ on each $\nu_B$. Each factor of $\Omega$ equals $1$ or $0$ according to whether $s_{i,j}s'_{i,j}\prod_{B\ni(i,j)}\nu_B$ is $+1$ or $-1$, so it enforces that a spin flips between consecutive slices if and only if an odd number of the bonds touching it are selected; and since $\tfrac12(1+x)=\lim_{K_4\to\infty}e^{K_4(x-1)}$ for $x=\pm1$, it is the limit of the ferromagnetic four-spin weight $\exp\big[K_4\big(s_{i,j}s'_{i,j}\nu_B\nu_{B'}-1\big)\big]$ (three-spin at a boundary site). Every weight in Eq.~(\ref{eq:trotter}) is thus of the form $\exp\big(\sum_AK_A\,s_A\big)$ with $K_A\geq0$, some infinite, for a classical Ising system with spins $\{s^{(\tau)}_{i,j},\nu^{(\tau)}_B\}$. The Griffiths--Kelly--Sherman inequalities~\cite{Griffiths1967a,Griffiths1967b,Kelly1968,Ginibre1970} hold for such a system: $\langle s_A\rangle\geq0$, $\langle s_As_B\rangle\geq\langle s_A\rangle\langle s_B\rangle$, and consequently every $\langle s_A\rangle$ is non-decreasing in every $K_A$. Equal-time products of $\sigma^z$'s are products of the classical spins on one slice, and the inequalities survive the limits $K_4\to\infty$, $M\to\infty$ and $\beta\to\infty$, all taken in finite dimension. This gives property (a). Property (b) follows from the monotonicity: increasing $J_z$ increases the ferromagnetic couplings $\epsilon J_z$, while increasing $J_x$ decreases $K$ (a selected bond becomes cheaper), which lowers all $\sigma^z$ correlations.

Note that the sign of $J_x$ matters in Eq.~(\ref{eq:bond_variables}) only through the matrix elements of $-\mathcal{H}$ being non-negative; for $J_x<0$ one should first apply the sublattice rotation of Sec.~\ref{sec:model}. The comparison model $\mathcal{H}'$ of Theorem~\ref{thm-1} is the same classical system with the couplings $\epsilon J_z$ deleted on all columns but one; the bond weights, which encode the dynamics of the neighbouring columns, are left untouched, which is why the static field in the comparison chain comes out as $2J_x$ and not as something divergent.

\end{document}